\documentclass{iopjournal}
\usepackage[english]{babel}
\usepackage[utf8]{inputenc}
\usepackage{amsmath}
\usepackage{amssymb}
\usepackage{csquotes}
\usepackage[style=nature, backend=biber]{biblatex}
\usepackage{ragged2e}
\usepackage{siunitx}
\AtEveryBibitem{\clearfield{issn}}

\begin{document}

\articletype{Paper} 

\title{Pulsed-field travelling-wave magnetophoresis of magnetic microparticles II: analytic shift velocity of the potential-energy-landscape minima}

\author{Nikolai Weidt,$^{1,*}$\orcid{0000-0003-4943-6895} Yahya Shubbak,$^1$\orcid{0009-0008-5998-5859} Jonas Bugase,$^1$\orcid{0000-0003-2966-3724} Rico Huhnstock,$^1$\orcid{0000-0002-3326-8084} and Arno Ehresmann$^{1,*}$\orcid{0000-0002-0981-2289}}

\affil{$^1$Kassel University, Institute of Physics, Center for Interdisciplinary Nanostructure Science and Technology (CINSaT), and Joint Lab for Artificial Intelligence Methods for Experiment Design (AIM-ED) of Kassel University and Helmholtz-Zentrum Berlin für Materialien und Energie, Heinrich-Plett-Straße 40, D-34132 Kassel, Germany}

\affil{$^*$Authors to whom any correspondence should be addressed.}

\email{nw@uni-kassel.de, ehresmann@physik.uni-kassel.de}


\begin{abstract}
\justifying
In pulsed-field travelling-wave magnetophoresis (PF-TWM), superparamagnetic microparticles (SPPs) are transported close to a surface by superposing independent, periodic homogeneous field pulses along orthogonal axes on a laterally periodic magnetic field landscape (MFL). In Part I of this series, the dynamic potential energy landscape (dPEL) of the SPPs was calculated in the first-harmonic model, and both numerical simulations and experiments showed that unequal amplitudes of two sinusoidal pulses of equal frequency and a relative phase difference of $\pi/2$ modulate the shift velocity of the dPEL minima at twice the pulse frequency, while the mean velocity remains $d\nu$. Here, we derive the shift velocity analytically. For arbitrary pulse shapes, and within the first-harmonic model, the angular velocity of the dPEL minima equals that of the external-field vector, independent of the MFL amplitude, the particle radius, and the particle susceptibility. For sinusoidal pulses of equal frequency, the minima obey $\tan(kx_{\mathrm{min}}) = r\tan(\omega t)$ with the amplitude ratio $r = H_{\mathrm{ext},x,0}/H_{\mathrm{ext},z,0}$, giving the closed-form velocity $v(t) = d\nu\,r/(r^2\sin^2\omega t + \cos^2\omega t)$. This proves the numerically found rule that the velocity oscillates between $\min(r,1/r)\,d\nu$ and $\max(r,1/r)\,d\nu$ around the mean $d\nu$. As a function of position, the velocity is $d\nu\,(r\cos^2 kx_{\mathrm{min}} + r^{-1}\sin^2 kx_{\mathrm{min}})$: for $r<1$ the minima dwell over the domain walls for a fraction $(2/\pi)\arctan(1/r)$ of the time. The analytic velocities agree with grid-based simulations within $\num{4e-5}\,d\nu$ at about three orders of magnitude lower computational cost. Combined with the analytic maximum magnetic force, they yield a closed-form critical frequency for adiabatic transport, $\nu_\mathrm{c} \propto \min(H_{\mathrm{ext},x,0},H_{\mathrm{ext},z,0})^2/\max(H_{\mathrm{ext},x,0},H_{\mathrm{ext},z,0})$, which provides a design rule for sorting particles by magnetic mobility.
\end{abstract}

\section{Introduction}
\justifying
Pulsed-field travelling-wave magnetophoresis (PF-TWM) of superparamagnetic microparticles (SPPs) promises extensive control of SPP motion in a quiescent liquid by superposing individual pulses of homogeneous magnetic fields along different Cartesian axes on static magnetic field landscapes (MFLs) that are laterally periodic on the micron scale. Such control is a prerequisite for the efficient use of SPPs in lab-on-chip systems for biomedical diagnostics \cite{vanReenen.2014, Issadore.2014, Rampini.2016}. As in conventional rotating-field travelling-wave magnetophoresis (RF-TWM) \cite{Yellen.2007, Yellen.2009, Rampini.2016}, the MFLs can be created by topographic micromagnets \cite{Yellen.2007, Gunnarsson.2005, Klingbeil.2020}, by naturally occurring \cite{Tierno.2009}, or by engineered domains \cite{Ehresmann.2011, Holzinger.2015} in topographically flat thin-film systems. Above garnet films, the transition from phase-locked to sliding motion above a critical frequency has been analysed for circularly polarized rotating fields \cite{Straube.2013}, and for elliptically polarized fields, i.e.\ unequal amplitudes, a decrease of the critical frequency with increasing ellipticity was found \cite{Straube.2014}.
In contrast to RF-TWM, PF-TWM exploits the full parameter space of the individual pulses: amplitudes, pulse shapes, frequencies, and relative phases.

In Part I of this series \cite{Ehresmann.2026PartI}, the first-harmonic model of RF-TWM \cite{Yellen.2007, Yellen.2009} was extended to PF-TWM over periodic \si{\micro\meter}-wide parallel-stripe domains with head-to-head (hh)/tail-to-tail (tt) relative magnetization orientations in adjacent stripes. The amplitude of a first-harmonic approximation to the true MFL was derived from the exact stray field of the periodic domain-wall charges. The averaged induced magnetic moment of an SPP, consisting of non-interacting, spherically symmetrically distributed superparamagnetic grains in a non-magnetic polymer matrix, is exactly described by the point-dipole approximation by averaging the field over the SPP volume, as long as the magnetic response of the grains is in the linear regime of the external field. For two sinusoidal pulses of equal frequency $\nu$ and a relative phase of $\pi/2$, the ratio $r = H_{\mathrm{ext},x,0}/H_{\mathrm{ext},z,0}$ of the pulse amplitudes turned out to control the dynamic potential energy landscape (dPEL) that is governed by the SPP magnetic moment as well as the effective field at the SPP location. For $r = 1$ the dPEL minima shift with the constant velocity $d\nu$ ($d$: MFL period), while for $r \neq 1$ the well depth, the maximum magnetic force, and the shift velocity oscillate at $2\nu$. The extreme shift velocities were found numerically to follow $v_{\mathrm{max}}/(d\nu) = \max(r,1/r)$ and $v_{\mathrm{min}}/(d\nu) = \min(r,1/r)$, and particle tracking of more than 500 adiabatically transported SPPs per field configuration confirmed the mean velocity $d\nu$ within \SI{2}{\percent} and the predicted velocity oscillations at $2\nu$ experimentally.

The shift velocity was determined in Part I only numerically, by locating the dPEL minima on a spatial grid at each time step. In this work (Part II), we derive an analytic expression. It explains our findings mathematically, makes the parameter dependencies explicit, speeds up minima-shift velocity calculations by orders of magnitude, and facilitates the generation of large training data sets for machine-learning-based control of SPP transport. We compare the outcome of the analytic expression for sinusoidal pulses of equal frequency, relative phase shift $\pi/2$, and varying amplitude ratio to the numerical results of Part I. Additionally, the obtained formula allows us to define a closed-form criterion for adiabatic SPP transport.

\section{The first-harmonic model of PF-TWM}
\begin{figure}
    \centering
    \includegraphics[width=0.75\linewidth]{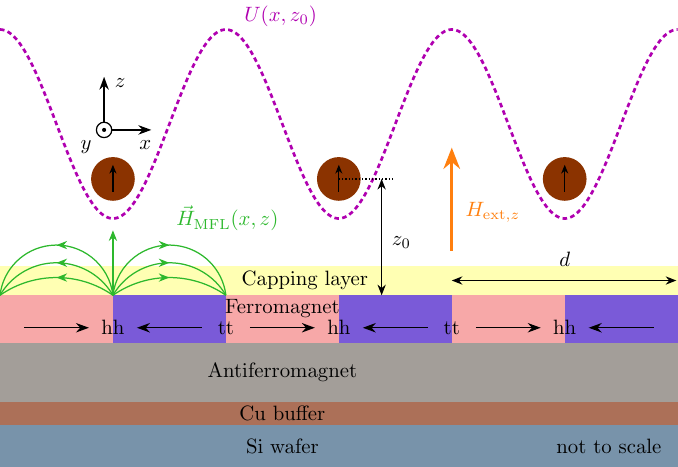}
    \caption{Sketch of the dPEL \(U(x,z_0)\) (purple dashed line) for SPPs (brown) in the magnetic stray field landscape \(\vec{H}_{\mathrm{MFL}}(x,z)\) (green) over an exchange-biased (EB) thin film system, magnetically patterned into parallel stripes of equal widths and extending along the $y$-direction. The remanent magnetizations of the ferromagnetic domains of the EB-system are indicated by black arrows; hh and tt mark the head-to-head and tail-to-tail domain walls. The dPEL is sketched for the situation when an external field (orange) is applied in $+z$-direction. At this instant, the SPPs are located in the dPEL minima above the hh domain walls, with their magnetizations pointing upwards. The origin of the coordinate system is defined as the middle of an hh domain wall on the surface of the ferromagnetic layer.}
    \label{fig:principle}
\end{figure}

In PF-TWM, the effective field at the SPP centre $(x,y,z_0)$ at time $t$ is the vector sum of the static, laterally periodic MFL and the time-dependent homogeneous external field pulses. The MFL realized experimentally in Part I is created by an exchange-biased (EB) thin-film system, patterned by ion-bombardment-induced magnetic patterning (IBMP) \cite{Mougin.2001b, Ehresmann.2004, Ehresmann.2006} into parallel-stripe domains of equal width along the $y$-direction with period $d$ and in-plane hh/tt remanent magnetization directions in adjacent domains, which maximize the magnetic charges and stray fields at the domain wall (DW) \cite{Holzinger.2013} (Fig.\,\ref{fig:principle}). In the first-harmonic model for the MFL and sinusoidal external field pulses, the effective field for pulses along $x$ and $z$ is \cite{Ehresmann.2026PartI}
\begin{equation}
   \vec{H}_{\mathrm{eff}}(x,z_0,t) = \begin{pmatrix} B(z_0) \sin(kx)+H_{\mathrm{ext},x,0} \sin(\omega_x t) \\ 0 \\ B(z_0) \cos(kx) + H_{\mathrm{ext},z,0} \sin(\omega_z t + \delta_{zx})\end{pmatrix},
   \label{eq:Heff}
\end{equation}
with $k = 2\pi/d$, the pulse amplitudes $H_{\mathrm{ext},x,0}$ and $H_{\mathrm{ext},z,0}$, the angular pulse frequencies $\omega_x$ and $\omega_z$, and the phase difference $\delta_{zx}$ between $z$- and $x$-pulses at $t = 0$. The amplitude of the fundamental Fourier component of the stray field of the periodic domain-wall charges at the height $z_0$ of the SPP centre above the ferromagnetic (FM) layer is \cite{Ehresmann.2026PartI}
\begin{equation}
   B(z_0) = \frac{4 M_\mathrm{s} t_{\mathrm{FM}}}{d}\, \mathrm{e}^{-k z_0},
   \label{eq:B}
\end{equation}
with the saturation magnetization $M_\mathrm{s}$ and thickness $t_{\mathrm{FM}}$ of the FM layer. Because each field component is a harmonic function above the magnetic layer, the field averaged over the SPP volume equals the field at its centre for any spherically symmetric distribution of superparamagnetic grains \cite{Ehresmann.2026PartI}.
The MFL field vector $\vec{H}_{\mathrm{MFL}} = B\,(\sin kx, 0, \cos kx)$ has a constant magnitude $B$ and rotates about the $y$-axis as a function of position: it points along $+z$ at $x=0$ (hh domain wall), along $+x$ at $x = d/4$, along $-z$ at $x = d/2$ (tt domain wall), and along $-x$ at $x = 3d/4$ \cite{Holzinger.2015}.

The dPEL of an SPP of volume $V$ with effective susceptibility $\bar{\chi} > 0$ in the linear-response regime is \cite{Ehresmann.2026PartI}
\begin{equation}
    U(x,z_0,t) = -\frac{1}{2}\bar{\chi}V \mu_0 \, \lvert\vec{H}_{\mathrm{eff}}(x,z_0,t)\rvert^2 .
    \label{eq:U}
\end{equation}
In this work, we restrict the discussion to pulses of equal frequency, $\omega_x = \omega_z = \omega = 2\pi\nu$, and a relative phase of $\delta_{zx} = \pi/2$, for which $H_{\mathrm{ext},z,0}\sin(\omega t + \pi/2) = H_{\mathrm{ext},z,0}\cos(\omega t)$ and
\begin{equation}
   U(x,z_0,t) = -\frac{1}{2}\bar{\chi} V \mu_0 \left[\big(B \sin(kx) + H_{\mathrm{ext},x,0} \sin(\omega t)\big)^2 + \big(B \cos(kx) + H_{\mathrm{ext},z,0} \cos(\omega t)\big)^2\right].
   \label{eq:U_sin}
\end{equation}
The only remaining control parameters are then the pulse frequency $\nu$ and the two amplitudes, or equivalently their ratio
\begin{equation}
   r = \frac{H_{\mathrm{ext},x,0}}{H_{\mathrm{ext},z,0}}.
   \label{eq:r}
\end{equation}
The derivation of the minimum positions and of the angular velocity in sections\,\ref{sec:minima} and \ref{sec:general_v}, however, holds for arbitrary pulses and is therefore given in its general form.

\section{Finding the dPEL minima}
\subsection{General equation for the dPEL minimum positions}
\label{sec:minima}
Since the prefactor in Eq.\,\eqref{eq:U} is negative and constant, the dPEL minima are located at the maxima of the squared effective field,
\begin{equation}
\min_x U(x,z_0,t) \quad \Longleftrightarrow \quad \max_x \lvert\vec{H}_{\mathrm{eff}}(x,z_0,t)\rvert^2.
   \label{eq:minmax}
\end{equation}
The SPP centres are assumed to move in a plane at fixed height $z_0$, and $U$ does not depend on $y$. To keep the notation compact, we define the instantaneous external field components
\begin{equation}
a(t) = H_{\mathrm{ext},x}(t), \qquad b(t) = H_{\mathrm{ext},z}(t),
\label{eq:ab}
\end{equation}
which, for the pulses of Eq.\,\eqref{eq:Heff}, are $a = H_{\mathrm{ext},x,0}\sin(\omega_x t)$ and $b = H_{\mathrm{ext},z,0}\sin(\omega_z t + \delta_{zx})$, and for the case studied here $a = H_{\mathrm{ext},x,0}\sin(\omega t)$ and $b = H_{\mathrm{ext},z,0}\cos(\omega t)$. At a given time $t_0$, $\vec{H}_{\mathrm{eff}} = (B\sin kx + a, 0, B\cos kx + b)$, and expanding the squared magnitude gives, with $\sin^2 (kx) + \cos^2 (kx) = 1$,
\begin{equation}
\lvert\vec{H}_{\mathrm{eff}}\rvert^2 = \underbrace{B^2 + a^2 + b^2}_{\text{independent of } x} + \; 2B\,\underbrace{\bigl(a\sin(kx) + b\cos(kx)\bigr)}_{\displaystyle \equiv\; f(x)}.
\label{eq:Hsq}
\end{equation}
The $x$-positions of the dPEL minima at time $t_0$ are, therefore, determined entirely by
\begin{equation}
f(x) = a\,\sin(kx) + b\,\cos(kx) = \sqrt{a^2+b^2}\,\sin(kx+\theta), \qquad \sin(\theta) = \frac{b}{\sqrt{a^2+b^2}},\quad \cos(\theta) = \frac{a}{\sqrt{a^2+b^2}}.
\label{eq:f}
\end{equation}
Its extrema follow from $\mathrm{d}f/\mathrm{d}x = k(a\cos kx - b\sin kx) = 0$, i.e.,\ $\tan(kx) = a/b$, and its maximum $+\sqrt{a^2+b^2}$ is reached where $\sin(kx)$ has the sign of $a$ and $\cos(kx)$ the sign of $b$,
\begin{equation*}
\sin(kx) = \frac{a}{\sqrt{a^2+b^2}}, \qquad \cos(kx) = \frac{b}{\sqrt{a^2+b^2}},
\end{equation*}
where $\frac{\mathrm{d}^2f}{\mathrm{d}x^2} = -k^2 f < 0$. The two-argument arctangent $\operatorname{atan2}(s,c)$ returns the unique angle in $(-\pi,\pi]$ whose sine and cosine have the signs of $s$ and $c$, so that the position of minimal potential energy is
\begin{equation}
x_{\mathrm{min}}(t_0) = \frac{1}{k}\,\operatorname{atan2}  \bigl(a(t_0), b(t_0)\bigr) \pmod{d}.
\label{eq:xmin}
\end{equation}
The full set of minima at time $t_0$ is $x_{\mathrm{min}}(t_0) + nd$, $n \in \mathbb{Z}$. The well depth is $\Delta U = 2\bar{\chi}V\mu_0 B\sqrt{a^2+b^2}$, in agreement with $\Delta U = 2\bar{\chi}V\mu_0 B\,Q(t)$ of Part I \cite{Ehresmann.2026PartI}, where $Q(t) = \sqrt{a^2+b^2}$ is the magnitude of the external field. Eq.\,\eqref{eq:xmin} is equivalent to the minimum position $x_{\mathrm{min}}(t) = \varphi(t)/k$ given there, with the quadrant of $\varphi$ made explicit by the two-argument arctangent.

\subsection{Geometric interpretation} 
At each time, the external field defines a vector $(a,b)$ in the $xz$-plane. Since $\lvert\vec{H}_{\mathrm{MFL}}\rvert = B$ is independent of $x$, $\lvert\vec{H}_{\mathrm{eff}}\rvert^2$ is largest where $\vec{H}_{\mathrm{MFL}}$ is parallel to the external field. The dPEL minimum is therefore located where the local MFL vector points along the external field, and Eq.\,\eqref{eq:xmin} simply returns the polar angle of $(a,b)$, measured from the $z$-axis, divided by $k$. Remarkably, $x_{\mathrm{min}}$ depends neither on $B$ nor on the SPP properties $R$ and $\bar{\chi}$.

\section{Shift velocity of the dPEL minima}
\subsection{General expression}
\label{sec:general_v}
The shift velocity of a minimum is the time derivative of its position. Following a single minimum requires a continuous branch of the $\operatorname{atan2}$ function, i.e.,\ $x_{\mathrm{min}}(t)$ must not jump by $\pm d$ at the branch cut. Differentiating $\tan(kx_{\mathrm{min}}) = a/b$ implicitly and using $\cos^2(kx_{\mathrm{min}}) = b^2/(a^2+b^2)$ gives
\begin{equation}
v(t) = \frac{\mathrm{d}x_{\mathrm{min}}}{\mathrm{d}t} = \frac{1}{k}\,\frac{\dot{a}\,b - a\,\dot{b}}{a^2 + b^2}.
\label{eq:v_general}
\end{equation}
The numerator is the signed two-dimensional cross product of $(a,b)$ and $(\dot a,\dot b)$, and the right-hand side times $k$ is the angular velocity of the external-field vector in the $xz$-plane. Eq.\,\eqref{eq:v_general} thus states that the dPEL minima move such that the local MFL vector co-rotates with the external field. It holds for arbitrary pulse shapes $a(t)$, $b(t)$, as long as the MFL is described by its first harmonic, and it is undefined only when $a = b = 0$. Then the $x$-dependent term of Eq.\,\eqref{eq:Hsq} vanishes, the dPEL is flat, and no minimum exists. Like $x_{\mathrm{min}}$, the velocity is independent of $B$, $z_0$, $R$, and $\bar{\chi}$: within the first-harmonic model, the motion of the dPEL minima is determined by the external field pulses alone.

\subsection{Example: Sinusoidal pulses of equal frequency and relative phase $\pi/2$}
For $a = H_{\mathrm{ext},x,0}\sin(\omega t)$ and $b = H_{\mathrm{ext},z,0}\cos(\omega t)$, Eq.\,\eqref{eq:xmin} becomes $x_{\mathrm{min}} = k^{-1}\operatorname{atan2}(r\sin(\omega t), \cos(\omega t))$, or
\begin{equation}
\tan(k x_{\mathrm{min}}) = r\,\tan(\omega t),
\label{eq:tan}
\end{equation}
with the branch chosen such that $kx_{\mathrm{min}}$ and $\omega t$ lie in the same quadrant. With $\dot a b - a\dot b = H_{\mathrm{ext},x,0}H_{\mathrm{ext},z,0}\,\omega$ and $\omega/k = d\nu$, Eq.\,\eqref{eq:v_general} yields
\begin{equation}
v(t) = \frac{H_{\mathrm{ext},x,0}H_{\mathrm{ext},z,0}\,\omega}{k\,\bigl(H_{\mathrm{ext},x,0}^2\sin^2(\omega t) + H_{\mathrm{ext},z,0}^2\cos^2(\omega t)\bigr)}
= d\nu\,\frac{r}{r^2\sin^2(\omega t) + \cos^2(\omega t)}.
\label{eq:v_sin}
\end{equation}
Eq.\,\eqref{eq:v_sin} is the central result of this work. The normalized velocity $v/(d\nu)$ depends only on the pulse amplitude ratio $r$ and on the pulse phase $\omega t$, but not on the absolute amplitudes. It has the following properties:
\begin{enumerate}
\item \textbf{Equal amplitudes} ($r = 1$): the denominator is 1 and $v = d\nu$ is constant. This is the result of RF-TWM \cite{Yellen.2007, Ehresmann.2026PartI}. The external-field vector moves on a circle with constant angular velocity.
\item \textbf{Extreme velocities}: the denominator oscillates at $2\omega$ between $1$ (at $\omega t = 0, \pi$) and $r^2$ (at $\omega t = \pi/2, 3\pi/2$). Hence
\begin{equation}
v(\omega t = 0,\pi) = r\,d\nu, \qquad v(\omega t = \pi/2, 3\pi/2) = \frac{d\nu}{r},
\label{eq:vext}
\end{equation}
which proves the rule $v_{\mathrm{max}}/(d\nu) = \max(r,1/r)$, $v_{\mathrm{min}}/(d\nu) = \min(r,1/r)$ found numerically in Part I \cite{Ehresmann.2026PartI}. The fast phase occurs when the pulse with the smaller amplitude is at its maximum, i.e.,\ when $Q(t)$, the well depth, and the maximum force are smallest.
\item \textbf{Mean velocity}: with $\int_0^{2\pi} \mathrm{d}\psi/(r^2\sin^2\psi + \cos^2\psi) = 2\pi/r$,
\begin{equation}
\langle v \rangle = \frac{1}{T}\int_0^T v(t)\,\mathrm{d}t = d\nu \quad \text{for all } r > 0,
\label{eq:vmean}
\end{equation}
because the external-field vector traverses an origin-centred ellipse once per period and $x_{\mathrm{min}}$ advances by exactly $d$, as already noted in Part I \cite{Ehresmann.2026PartI}.
\item \textbf{Velocity modulation}: the time derivative of Eq.\,\eqref{eq:v_sin} is
\begin{equation}
\dot{v}(t) = d\nu\,\omega\;\frac{r\,(1 - r^2)\,\sin(2\omega t)}{\bigl(r^2\sin^2(\omega t) + \cos^2(\omega t)\bigr)^2}.
\label{eq:vdot}
\end{equation}
It vanishes for $r = 1$ and scales with $d\nu\,\omega = 2\pi d\nu^2$. For a given geometry and frequency, the strength of the modulation is set by $r$ alone. Moreover, $v(t)$ for the ratio $1/r$ equals $v(t)$ for $r$ shifted by a quarter period, so exchanging the two amplitudes only shifts the fast phase from the domain centres to the domain walls (section\,\ref{sec:v_x}).
\item \textbf{Single-pulse limits} ($r \to 0$ or $r \to \infty$): the ellipse degenerates into a line through the origin. For $H_{\mathrm{ext},x,0} = 0$, $\operatorname{atan2}(0,b)$ switches between $0$ and $\pi$, and the minima jump between the hh ($x = 0$) and tt ($x = d/2$) domain walls each half period. For $H_{\mathrm{ext},z,0} = 0$ they jump between $x = \pm d/4$. The dPEL becomes flat at each zero crossing and $\langle v\rangle = 0$; hence, directed transport requires both pulses. In Eq.\,\eqref{eq:vext} this limit appears as $v_{\mathrm{min}} \to 0$ and $v_{\mathrm{max}} \to \infty$.
\end{enumerate}

\subsection{Velocity as a function of the minimum position}
\label{sec:v_x}
\begin{figure*}
    \centering
    \includegraphics[width=\textwidth]{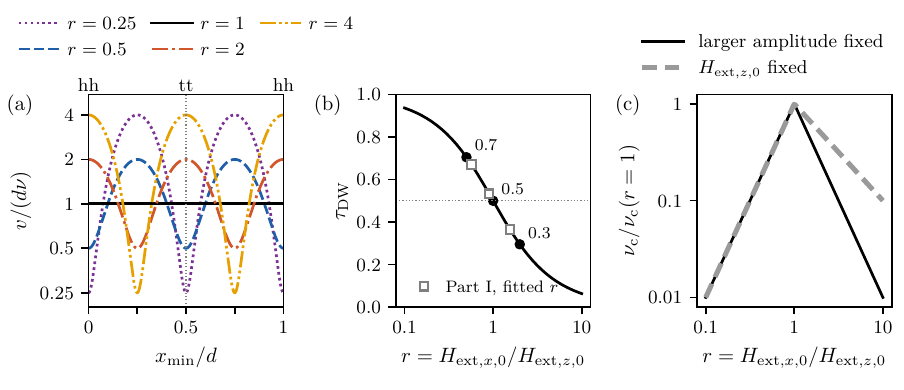}
    \caption{(a) Normalized shift velocity of the dPEL minima as a function of the minimum position over the domain pattern (Eq.\,\eqref{eq:v_x}) for different amplitude ratios $r$. hh and tt mark the head-to-head and tail-to-tail domain walls. (b) Fraction $\tau_{\mathrm{DW}}$ of the pulse period during which the dPEL minimum is located within $\pm d/8$ of a domain wall (Eq.\,\eqref{eq:tauDW}); filled circles mark the values given in the text, open squares the amplitude ratios fitted to the tracking data of Part I \cite{Ehresmann.2026PartI}. (c) Critical frequency for adiabatic transport (Eq.\,\eqref{eq:nuc}), normalized to its value for equal amplitudes, when the larger amplitude is kept fixed (solid) or when $H_{\mathrm{ext},z,0}$ is kept fixed (dashed). For $r<1$, both curves coincide.}
    \label{fig:position}
\end{figure*}

To express the shift velocity as a function of the position of the minimum over the domain pattern, we eliminate $\omega t$ from Eq.\,\eqref{eq:v_sin} with Eq.\,\eqref{eq:tan}. Writing the denominator of Eq.\,\eqref{eq:v_sin} as $\cos^2(\omega t)\,\bigl(1 + r^2\tan^2(\omega t)\bigr) = \cos^2(\omega t)/\cos^2(kx_{\mathrm{min}})$ and using $\cos^2(\omega t) = 1/\bigl(1+\tan^2(kx_{\mathrm{min}})/r^2\bigr)$ gives
\begin{equation}
v(x_{\mathrm{min}}) = d\nu\left(r\cos^2(kx_{\mathrm{min}}) + \frac{1}{r}\sin^2(kx_{\mathrm{min}})\right).
\label{eq:v_x}
\end{equation}
For $r < 1$, the dPEL minima move slowly above the domain walls ($kx_{\mathrm{min}} = 0, \pi$) and fast above the domain centres. For $r > 1$, the situation is reversed (Fig.\,\ref{fig:position}(a)). Since the time spent per length is $1/v$, adiabatically transported SPPs accumulate above the domain walls for $r<1$ and above the domain centres for $r>1$. The fraction of time during which the minimum is located within $\pm d/8$ of a domain wall follows from Eq.\,\eqref{eq:tan} as
\begin{equation}
\tau_{\mathrm{DW}} = \frac{2}{\pi}\arctan\left(\frac{1}{r}\right),
\label{eq:tauDW}
\end{equation}
which is $0.5$ for $r = 1$, $0.7$ for $r = 0.5$, and $0.3$ for $r = 2$ (Fig.\,\ref{fig:position}(b)). This quantifies the strongly asymmetric velocity oscillation found in Part I \cite{Ehresmann.2026PartI} for strongly different pulse amplitudes, where the minimum velocity persists over a large part of each half period and the maximum velocity is reached only in short bursts: for small $r$, the dPEL minima, and with them the adiabatically transported SPPs, rest above the domain walls for most of the period and move quickly across the domains; for large $r$, they rest above the domain centres.

\section{Comparison with numerical simulations}
\begin{figure*}
    \centering
    \includegraphics[width=\textwidth]{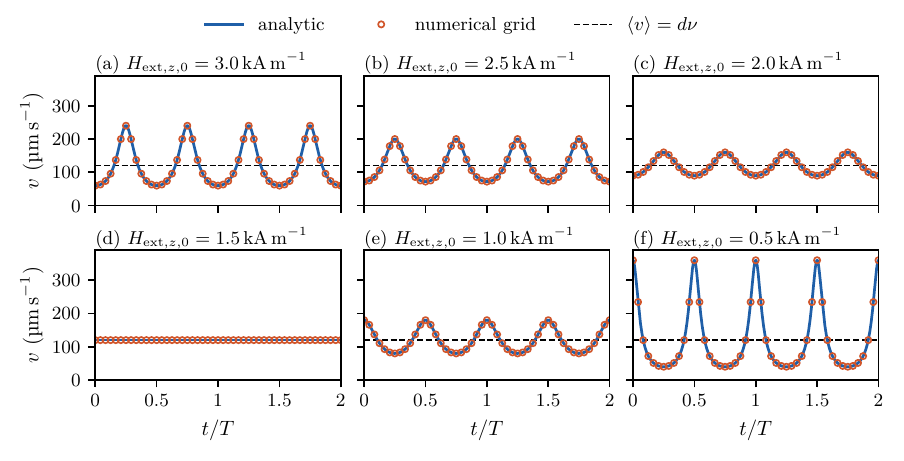}
    \caption{Shift velocity of the dPEL minima as a function of time, in units of the pulse period $T = 1/\nu$, for $\nu = \SI{12}{\hertz}$, $d = \SI{10}{\micro\meter}$, $H_{\mathrm{ext},x,0} = \SI{1.5}{\kilo\ampere\per\meter}$, and $z$-pulse amplitudes $H_{\mathrm{ext},z,0}$ decreasing from (a) \SI{3.0}{\kilo\ampere\per\meter} to (f) \SI{0.5}{\kilo\ampere\per\meter} (parameters of Fig.\,6 in Part I \cite{Ehresmann.2026PartI}). Solid lines: analytic expression, Eq.\,\eqref{eq:v_sin}. Open circles: numerical determination on a spatial grid (\SI{10}{\nano\meter} spacing, 2880 time steps per period, parabolic interpolation of the minimum positions, every 120th time step shown). Dashed lines: the mean shift velocity $\langle v\rangle = d\nu = \SI{120}{\micro\meter\per\second}$.}
    \label{fig:comparison}
\end{figure*}
Fig.\,\ref{fig:comparison} compares Eq.\,\eqref{eq:v_sin} with the grid-based numerical evaluation of Part I \cite{Ehresmann.2026PartI} for the same parameters ($R = \SI{1}{\micro\meter}$, $z_0 = \SI{1.6}{\micro\meter}$, $B = \SI{2.63}{\kilo\ampere\per\meter}$, $\nu = \SI{12}{\hertz}$). The analytic curves reproduce the minimum and maximum velocities of 60 and 240, 72 and 200, 90 and 160, 80 and 180, and 40 and \SI{360}{\micro\meter\per\second} for $H_{\mathrm{ext},z,0} = \SIlist[list-units=single]{3.0;2.5;2.0;1.0;0.5}{\kilo\ampere\per\meter}$, respectively, and the constant velocity of \SI{120}{\micro\meter\per\second} for equal amplitudes ($H_{\mathrm{ext},z,0} = \SI{1.5}{\kilo\ampere\per\meter}$). The largest deviation between the two methods is $\num{4e-5}\,d\nu$, which reflects the discretization error of the numerical grid in Part I. In the numerical approach, the phase of the minimum position has to be unwrapped at the period boundaries, and the velocity is obtained by finite differences.

The analytic expression requires one evaluation per time step, while the grid-based approach requires the evaluation of the dPEL at all $M$ grid points per time step, followed by a search for the minimum and an interpolation. For the grid of Part I ($M = 1000$ points per period), the analytic evaluation in a vectorized Python implementation is three orders of magnitude faster and free of discretization and unwrapping errors.

\section{Consequences for adiabatic transport and particle sorting}
SPPs act as probes of the dPEL minima only if they are transported adiabatically, i.e.,\ if the maximum lateral magnetic force exceeds the viscous drag at the instantaneous shift velocity at all times. In Part I \cite{Ehresmann.2026PartI}, the maximum force was obtained as $F_{x,\mathrm{max}}(t) = \bar{\chi}V\mu_0 k\,B\,Q(t)$ with $Q(t) = \sqrt{a^2+b^2} = H_{\mathrm{ext},z,0}\sqrt{r^2\sin^2\omega t + \cos^2\omega t}$, and Eq.\,\eqref{eq:v_sin} can be written as $v(t) = d\nu\,H_{\mathrm{ext},x,0}H_{\mathrm{ext},z,0}/Q(t)^2$. The drag is $\gamma v(t)$, with the near-wall drag coefficient $\gamma = 6\pi\eta R f_\parallel$, the dynamic viscosity $\eta$ of the liquid, and the wall-correction factor $f_\parallel$ \cite{Goldman.1967}. Inserting $v(t)$ and $F_{x,\mathrm{max}}(t)$ into the quasi-static condition $\gamma v(t) \le F_{x,\mathrm{max}}(t)$ gives an upper bound for the pulse frequency,
\begin{equation}
\nu \le \frac{\bar{\chi}V\mu_0 k\,B}{\gamma d}\,\frac{Q(t)^3}{H_{\mathrm{ext},x,0}H_{\mathrm{ext},z,0}},
\label{eq:nu_bound}
\end{equation}
which must hold at all times $t$.
The ratio $v/F_{x,\mathrm{max}} \propto Q^{-3}$ is largest when $Q$ is smallest, i.e.,\ in the fast phase, where $Q = \min(H_{\mathrm{ext},x,0},H_{\mathrm{ext},z,0})$. The critical frequency for adiabatic transport is therefore
\begin{equation}
\nu_\mathrm{c} = \frac{\bar{\chi}V\mu_0 k\,B}{\gamma d}\;\frac{\min(H_{\mathrm{ext},x,0},H_{\mathrm{ext},z,0})^2}{\max(H_{\mathrm{ext},x,0},H_{\mathrm{ext},z,0})}.
\label{eq:nuc}
\end{equation}
For the experiments of Part I \cite{Ehresmann.2026PartI} ($R = \SI{1.4}{\micro\meter}$, $\bar{\chi} = 0.383$, SPP-centre height $z_0 \approx \SI{3.3}{\micro\meter}$ above the FM layer and hence $B = \SI{0.91}{\kilo\ampere\per\meter}$, $f_\parallel \approx 2.4$ for a gap of about \SI{100}{\nano\meter} between SPP and capping surface, and $\eta \approx \SI{1}{\milli\pascal\second}$), Eq.\,\eqref{eq:nuc} yields $\nu_\mathrm{c} \approx \SI{10}{\hertz}$ for $H_{\mathrm{ext},x,0} = H_{\mathrm{ext},z,0} = \SI{2}{\kilo\ampere\per\meter}$ and $\nu_\mathrm{c} \approx \SI{5}{\hertz}$ for $r = 0.5$ and $r = 2$ (amplitudes of \SIlist[list-units=single]{2;4}{\kilo\ampere\per\meter}), in agreement with the estimates given there. 
For elliptically polarized rotating fields above garnet films, a decrease of the critical frequency with increasing ellipticity $\beta = (r^2-1)/(r^2+1)$ was found \cite{Straube.2014}. Eq.\,\eqref{eq:nuc} gives a closed-form, conservative estimate of this decrease: at fixed $H_{\mathrm{ext},x,0}^2 + H_{\mathrm{ext},z,0}^2$, $\nu_\mathrm{c}(\beta)/\nu_\mathrm{c}(0) = (1-\lvert\beta\rvert)/\sqrt{1+\lvert\beta\rvert}$.
If the larger amplitude is kept fixed, $\nu_\mathrm{c}$ decreases as $\min(r,1/r)^2$ (Fig.\,\ref{fig:position}(c)). Note that Eq.\,\eqref{eq:nuc} is a sufficient, conservative condition derived in the quasi-static limit; inertia-free SPPs that lag behind the minimum experience a restoring force $F_{x,\mathrm{max}}\sin(k\Delta x)$, so that adiabatic transport breaks down once the lag reaches $d/4$.

Eq.\,\eqref{eq:nuc} separates the particle-specific factor $\bar{\chi}V B(z_0)/\gamma \propto \bar{\chi}R^2 \mathrm{e}^{-kz_0}/f_\parallel$ from the field-specific factor $\min(H)^2/\max(H)$. At fixed $\nu$ and fixed mean velocity $d\nu$, the amplitude ratio can therefore be tuned such that $\nu_\mathrm{c}$ of one particle species lies above and that of another species below the operating frequency. Then only the first species follows the dPEL minima adiabatically, whereas the second one slips. Compared with a variation of the frequency alone, which changes the mean transport velocity, the pulse amplitudes shift the threshold common to all species at constant throughput; the ratio of the critical frequencies of two species is set by the particle-specific factors alone.

\section{Conclusion}
We have derived an analytic expression for the shift velocity of the minima of the dynamic potential energy landscape of superparamagnetic particles in pulsed-field travelling-wave magnetophoresis within the first-harmonic model. For arbitrary pulse shapes, the minima move such that the local stray-field vector co-rotates with the external field, independent of the stray-field amplitude and of the particle properties. For sinusoidal pulses of equal frequency and relative phase $\pi/2$, the position of the minima obeys $\tan(kx_{\mathrm{min}}) = r\tan(\omega t)$, and the shift velocity is $v(t) = d\nu\,r/(r^2\sin^2\omega t + \cos^2\omega t)$. This proves the rule for the extreme velocities, $\min(r,1/r)\,d\nu$ and $\max(r,1/r)\,d\nu$, found numerically in Part I of our series, and reproduces the mean velocity $d\nu$ \cite{Ehresmann.2026PartI}. The velocity as a function of minima position shows that, for $r<1$, the minima dwell above the domain walls for a fraction $(2/\pi)\arctan(1/r)$ of the time, which explains the step-wise transport at strongly different amplitudes. The analytic velocities agree with the grid-based simulations of Part I within $\num{4e-5}\,d\nu$ at about three orders of magnitude lower computational cost. This makes the analytic approach well suited for generating large training data sets for machine-learning-based experiment control. Combining the analytic velocity with the analytic maximum force gives a closed-form critical frequency for adiabatic transport, $\nu_\mathrm{c} \propto \min(H_{\mathrm{ext},x,0},H_{\mathrm{ext},z,0})^2/\max(H_{\mathrm{ext},x,0},H_{\mathrm{ext},z,0})$, providing a design rule for sorting particles by their magnetic mobility at constant mean transport velocity. Since Eq.\,\eqref{eq:v_general} for the time-dependent shift velocity holds for arbitrary pulse shapes, it also forms the basis for the treatment of different pulse frequencies and relative phases in Part III.

\ack{Y.Sh. gratefully acknowledges support from the Joint Lab “Artificial Intelligence Methods for Experiment Design (AIM-ED)” between Helmholtz-Zentrum Berlin für Materialien und Energie and Universität Kassel. J.B. gratefully acknowledges support by a Georg-Forster scholarship of the Alexander von Humboldt Foundation.}

\funding{Funding by the Deutsche Forschungsgemeinschaft (DFG; project nos. 514858524, 433501699, 361379292, and 361396165) is gratefully acknowledged.}

\roles{NW developed the calculations, performed the numerical simulations, and wrote parts of the manuscript. AE wrote parts of the manuscript. AE and RH conceived the work and acquired funding. All authors discussed the results and improved the manuscript.}

\data{The data that support the findings of this study are openly available at the following URL/DOI: \url{https://doi.org/10.48662/daks-577} (scripts for the analytic evaluation and sources of Figs.\,1--3 of this work) \cite{Weidt.2026data} and \url{https://doi.org/10.48662/daks-534.2} (grid-based simulations and particle-tracking data of Part I) \cite{Bugase.2026data}.}

\printbibliography

\end{document}